\documentclass[
superscriptaddress,
 amsmath,amssymb,
 aps,
prx,
twocolumn,
longbibliography]{revtex4-2}

\usepackage{xcolor}
\usepackage{graphicx}
\usepackage{dcolumn}
\usepackage{bm}
\usepackage{soul}
\usepackage{ulem}
\usepackage{tikz}
\usepackage[colorlinks=true,citecolor=blue,linkcolor=magenta]{hyperref}
\usetikzlibrary{quantikz2}

\newcommand{\vtheta}{\boldsymbol{\theta}}

\definecolor{DarkGreen}{RGB}{99,140,98}

\begin{document}

\title{SNAP: a global synthesis protocol for quantum circuits}

\author{Sohan Ghosh}
\thanks{These authors contributed equally to this work, and are ordered alphabetically.}
~\affiliation{Department of Physics, University of California, Davis, CA 95616, USA}

\author{David Raveh}
\thanks{These authors contributed equally to this work, and are ordered alphabetically.}
~\affiliation{Los Alamos National Laboratory, Theoretical Division, Los Alamos, NM}
~\affiliation{Department of Physics and Astronomy, Rutgers University, Piscataway, NJ 08854-8019, USA}

\author{Lukasz Cincio}
~\affiliation{Los Alamos National Laboratory, Theoretical Division, Los Alamos, NM}

\author{Isaac H. Kim}
~\affiliation{Department of Computer Science, University of California, Davis, CA 95616, USA}

\date{December 3, 2026}
\begin{abstract}

In fault-tolerant quantum computation, one often needs to synthesize arbitrary single-qubit rotations into a discrete gate set such as Clifford+$T$. It is commonly stated in the literature that these rotations are costly, especially when they need to be approximated to high precision. We introduce a synthesis method that can substantially reduce the cost of rotations for many applications of interest, such as state preparation and Trotterized time evolution. Instead of using the common approach where each rotation in the circuit is independently synthesized with a local error objective, we instead consider a global error objective. We build a library of ``cheap'' rotation angles which decompose into few $T$ gates, and consider ``snapping'' a rotation angle to one of these cheap angles. The key idea is that with a global objective, we can efficiently estimate if the increased error from a SNAP can be recovered by modifying other angles in the quantum circuit. We find that the SNAP synthesis protocol gives substantial improvements for both state preparation and time evolution. Finally, we illustrate these improvements with an end-to-end resource analysis for a dynamic structure factor (DSF) calculation for a 1D XXZ chain on 80 qubits. For the largest circuit in the DSF calculations, we show that while local synthesis approaches would require 458k or 118k $T$ gates (depending on the synthesis method),
the SNAP protocol achieves the same error with 54k $T$ gates.
\end{abstract}

\maketitle

\section{Introduction}
\label{sec:introduction}

One of the most important applications of quantum computers is the simulation of physical systems that appear in nature~\cite{feynman2018simulating,lloyd1996universal}. In recent years, there has been a considerable amount of progress in the development of quantum computing hardware, enabling experiments that are capable of probing the behavior of quantum systems that are difficult to simulate classically~\cite{Arute2019,Mi2021,Mi2022,Kim2023,Andersen2025,GoogleOTOC2025,Haghshenas2026}. However, the noise in these systems sets a hard limit on the number of operations that can be applied before the result becomes unreliable. It is widely accepted that some form of quantum error correction is necessary to overcome this issue~\cite{Shor1995}.

While quantum error correction can reduce the error rate, using it comes with its own set of challenges. For instance, fault-tolerant quantum computation is typically implemented using a discrete universal gate set, necessitating the approximation of arbitrary continuous rotations by sequences of these gates. While this problem can be solved by synthesis methods that asymptotically incur a polylogarithmic overhead in the precision, the actual cost of these operations remains substantial~\cite{Kitaev1997,DawsonNielsen2006,RossSelinger,Kliuchnikov2022,Reiher2017,Childs2018PNAS,Kivlichan2020,SunKoczor2026}.

\begin{figure*}[t]
\centering
\includegraphics{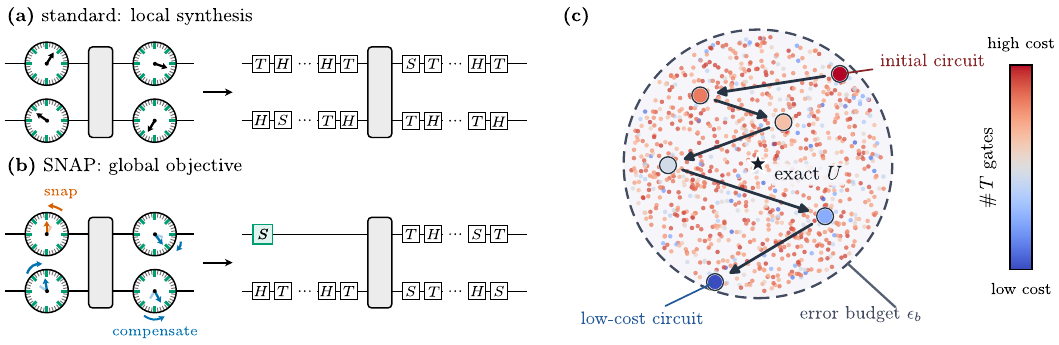}
\caption{An illustration of the SNAP protocol. (a) Each dial is an $R_z$ rotation whose needle shows its angle, the green notches mark the few angles that Clifford+$T$ implements exactly at low cost, the gray ticks mark the many exact angles that cost more, and the tall box is a two-qubit Clifford gate. Synthesizing each rotation on its own to a small error replaces it with a long sequence of $T$ and Clifford gates. (b) A single SNAP moves one needle (orange) onto a green notch, while the remaining needles (blue) are adjusted to compensate. The snapped angle then has a cheap synthesis, here an $S$ gate. (c) A sequence of snaps that optimizes over the global number of $T$ gates while maintaining a global error budget $\epsilon_b$. The landscape is a continuous set of circuits $U(\vtheta)$ within an $\epsilon_b$ ball of the target unitary $U$. The colored points indicate the cost of discrete synthesis choices; the SNAP protocol gives a scalable approach to sequentially snapping each angle.}
\label{fig:idea}
\end{figure*}

A commonly discussed application of quantum computers is the simulation of Trotterized dynamics~\cite{Trotter1959,Suzuki1991,Abrams1997,Childs2018PNAS,Childs2021TrotterError,Kivlichan2020,Campbell2022Hubbard,Yoshioka2024}. This entails applying rotations whose angles depend sensitively on various parameters, such as the underlying Hamiltonian and the evolution time. Such rotations, in turn, consume a large number of non-Clifford gates (e.g., $T$-gates), which tend to be more costly than the Clifford gates~\cite{BravyiKitaev2005,Knill2005,Fowler2012,BravyiHaah2012,CampbellTerhalVuillot2017,Litinski2019magic,GidneyFowler2019}, although recent progress on magic state preparation has narrowed this gap~\cite{GidneyShuttyJones2024,Rosenfeld2025,DaguerreKim2025,Daguerre2025,Dasu2025}. Thus there have been considerable efforts aiming to reduce the cost of these rotations~\cite{Gidney2018,Kivlichan2020,Jones2014Fourier,Nam2020AQFT,Campbell2017mixing,Hastings2017,Koczor2024Interp,DuclosCianci2015,Landahl2013,CampbellOGorman2016,Akahoshi2024STAR,Toshio2025,Amy2014Matroid,Nam2018Auto,Heyfron2019,Kissinger2020,Bothe2026}.

It should be noted that in almost all of these works there is an implicit assumption on how one would compile a quantum algorithm (such as time evolution) down to a set of elementary fault-tolerant gates. This would be done by approximating a target unitary by a sequence of simple gates, such as rotations and two-qubit gates. The continuous gates are subsequently synthesized in terms of the elementary gate set. In this process, there is often a target accuracy for the unitary at hand, which translates into the target accuracy of the individual rotations.

The synthesis approaches in the literature are inherently local approaches, taking each rotation gate independently and synthesizing it to some precision $\epsilon_{\text{synth}}$~\cite{RossSelinger,Kliuchnikov2022,Morisaki2025}. However, for important applications such as state preparation and time evolution, it is understood that pieces of a quantum circuit can be classically simulated using tools such as tensor networks. Indeed, to implement state preparation on a quantum computer, one often uses classical tools to approximate the ground state, which is then compiled to rotations and two-qubit gates to some precision $\epsilon$. Similarly, time evolution can be simulated classically for small times $t$. This fact has previously been used to compress evolution circuits for fixed evolution error $\epsilon$~\cite{Lin2021compressed,McKeever2023classically,Kotil2024riemannian,Causer2024scalable,Gibbs2025deep,Le2025riemannian,Gibbs2025infinite,Zhang2026scalable}. The essential premise of our rotation synthesis approach is to take advantage of our ability to classically simulate these pieces, with the synthesis objective going from a local objective to a global objective.

There are certain special rotations that are low-magic and can be implemented with few $T$ gates; ideally we would synthesize our rotations to these special ones as much as possible. We refer to such a replacement as a SNAP. However, one can expect many SNAPs to increase the error of the synthesized circuit, which is why local approaches will rarely implement such a replacement. However, with access to the global objective, we can consider if the error from a SNAP can be reduced by modifying the rotations in the remainder of the circuit.

Fig. \ref{fig:idea} illustrates this idea: rather than independently synthesizing each angle (Fig \ref{fig:idea}(a)), we compensate for a SNAP by adjusting the remaining angles in the circuit (Fig \ref{fig:idea}(b)). Fig \ref{fig:idea}(c) shows a sequence of SNAPs that maintain a global error budget $\epsilon_b$, with the global $T$-gate cost decreasing with each SNAP.

The rest of the paper is organized as follows. In Sec.~\ref{sec:snap}, we describe the SNAP protocol at a high level, including the library of cheap rotation gadgets and the Hessian-based estimate of whether a SNAP is recoverable. In Sec.~\ref{sec:stateprep}, we apply SNAP to the preparation of tensor-network ground states. In Sec.~\ref{sec:time_evolution}, we apply SNAP to time-evolution circuits and compare it with Trotter-based approaches. In Sec.~\ref{sec:end-to-end}, we consider end-to-end resource requirements for the quantum simulation of a dynamic structure factor (DSF) calculation, comparing the standard synthesis approaches with the SNAP protocol. In Sec.~\ref{sec:discussion}, we discuss the limitations and possible extensions of our approach. Appendix \ref{sec:appendix} provides supplementary state preparation and evolution results.

\section{SNAP Compilation}
\label{sec:snap}

The \textit{SNAP protocol} is a broadly applicable approach for approximating a target unitary/state using a discrete gate set. The primary focus of this paper concerns the standard Clifford+$T$ gate set due to its relevance to fault-tolerant quantum computation. However, the discussions in this section should make it obvious that the method itself is applicable to any gate set. The main purpose of this section is to describe this method at a high level.

Let us begin with a general discussion on the existing approaches for approximating quantum circuits, such as state preparation and time evolution used in simulation of quantum many-body systems. Many of these circuits are first expressed in terms of a continuous gate set, such as Clifford+$R_z$ or gates in $SU(2)$. Then the main objective of quantum compilation is to convert these continuous gates into Clifford+$T$. In the end, one aims to use the minimal number of Clifford and $T$-gates while ensuring that the error $\epsilon$ of the compiled circuit stays below a target error budget $\epsilon_b$.

Conventionally, one would obtain a circuit consisting of these continuous gates that approximates the true target unitary (such as Clifford+$R_z$), synthesize the continuous gates into discrete gates with an error $\epsilon_{\text{synth}}$ (such as Clifford+$T$), so that the final synthesized circuit has an error $\epsilon<\epsilon_b$. It is typical that the circuit error, at the global level, can be efficiently computed. For instance, for the state preparation circuit, one often has a target state that can be expressed by a tensor network state~\cite{White1992,Schollwock2011,EvenblyVidal2009}, in which case the overlap between that state and the state prepared by a discrete gate set can be estimated directly. For short-time evolutions, it is often possible to estimate the approximation error, often yielding circuits that are more efficient than the Trotter-Suzuki decomposition in terms of gate count and depth~\cite{Lin2021compressed,McKeever2023classically,Kotil2024riemannian,Causer2024scalable,Gibbs2025deep,Le2025riemannian,Gibbs2025infinite,Zhang2026scalable}. Indeed, often it is with such a capability that the original (unsynthesized) Clifford+$R_z$ circuit is  generated in the first place.

Despite having access to the global circuit objective $\epsilon$, the standard synthesis protocols are local, in the sense that the synthesis of the continuous gates is treated independently of each other. In the SNAP protocol, we consider synthesis while taking advantage of having a global objective. Naively, one can imagine that some rotations are more important than others, so that they can be synthesized with different precisions. Further, one could imagine that there is some degree of freedom in the circuit, allowing for some angles to be replaced with very cheap gates, while adjusting the other angles to compensate for such a change.

To make this idea work, two choices have to be made: i) a library of ``cheap'' rotation gadgets that can approximate a continuous gate set, such as $R_z$ or $SU(2)$ rotations and ii) a method for replacing rotations with the gadgets in i), while adjusting the other angles so as to compensate within the global objective. We describe concrete choices for each of the components that we found to be effective in Section~\ref{sec:snap_library} and Section~\ref{sec:snap_hessian}. We then provide a more detailed account on the overall methodology in Section~\ref{sec:snap_protocol_consolidated}.

\subsection{Rotation gadgets}
\label{sec:snap_library}

\begin{figure}[t]
\centering
\includegraphics[width=\columnwidth]{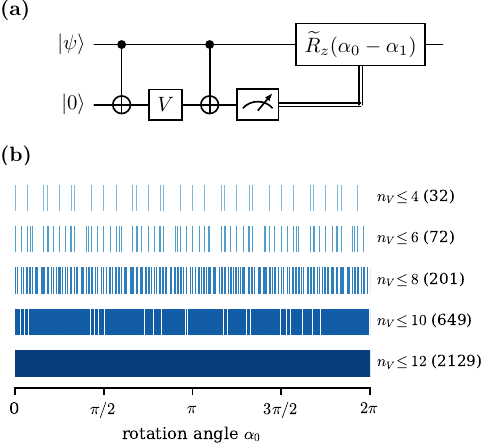}
\caption{(a) Our gadget for $R_z(\alpha_0)$. When the measurement fails, the gadget applies $R_z(\alpha_1)$ instead, and the fallback $\widetilde{R}_z(\alpha_0-\alpha_1)$ corrects it to $R_z(\alpha_0)$. We synthesize the fallback at high precision with KN and count its $T$ gates in the expected $T$-count of the gadget. (b) Rotation angles that can be implemented exactly by such a gadget with success probability $p \geq 0.9$. Each row shows the angles $\alpha_0$ that the gadget implements on success with at most the indicated number of $T$ gates, $n_V$, with the number of angles in parentheses. This count excludes the fallback. The set becomes dense quickly: at $n_V \leq 16$ and $n_V \leq 20$ there are $24\,945$ and $267\,889$ angles, respectively.}
\label{fig:gadget}
\end{figure}

We use two methods to synthesize a rotation
\begin{equation}
R_z(\theta) = e^{-i\theta Z/2} = \begin{pmatrix} e^{-i\theta/2} & 0 \\ 0 & e^{i\theta/2} \end{pmatrix}
\label{eq:rz}
\end{equation}
to a precision $\epsilon_{\text{synth}}$ in Clifford+$T$: one gives deterministic circuits without ancillas, and the other probabilistic circuits~\cite{paetznick2014,BRS2014} with one ancilla qubit and a measurement. The first is the Ross--Selinger (RS) algorithm~\cite{RossSelinger}, whose circuits have close to the fewest $T$~gates that any ancilla-free circuit needs. The second is the fallback protocol~\cite{BRSfallback} in the version of Kliuchnikov et al.~\cite{Kliuchnikov2022}, which we use without mixing~\cite{Campbell2017mixing,Hastings2017} and call KN\@. Its measurement succeeds with high probability, in which case the circuit applies an exact $R_z$ rotation by an angle close to $\theta$. On failure, a fallback circuit corrects the rotation. To leading order, a typical rotation costs $3\log_2(1/\epsilon_{\text{synth}})$ $T$~gates with RS~\cite{RossSelinger} and an expected $\log_2(1/\epsilon_{\text{synth}})$ $T$~gates with KN~\cite{Kliuchnikov2022}. Our gadgets are based on the latter.

Figure~\ref{fig:gadget}(a) shows our gadget, and it is defined in terms of two pieces: the unitary $V$ and the rotation conditioned on the measurement outcome ($\widetilde{R}_z(\alpha_0 - \alpha_1)$). Here $V$ is a single-qubit unitary that can be exactly synthesized by Clifford+$T$. It is of the following form
\begin{equation}
V = \frac{1}{\sqrt{2}^{\,k}} \begin{pmatrix} u & -v^{*} \\ v & u^{*} \end{pmatrix}, \qquad u, v \in \mathbb{Z}[\omega],
\label{eq:gadget_V}
\end{equation}
where $\omega = e^{i\pi/4}$, $|u|^2 + |v|^2 = 2^{k}$, and $k$ is a non-negative integer~\cite{KMM2013, giles2013}. Importantly, given a unitary of the form of Eq.~\eqref{eq:gadget_V}, it is possible to find the optimal Clifford+$T$ decomposition using the method of Ref.~\cite{KMM2013}. Depending on the measurement outcome $m$, the state becomes $R_z(\alpha_m)\ket{\psi}$ (up to a global phase), where
\begin{equation}
\alpha_m = \begin{cases} -2\arg u, & m = 0, \\ \pi - 2\arg v, & m = 1. \end{cases}
\label{eq:gadget_branches}
\end{equation}
The success outcome $m=0$ occurs with probability $p = |u|^{2}/2^{k}$, and the failure outcome $m=1$ with probability $1-p = |v|^{2}/2^{k}$. Neither probability depends on $\ket{\psi}$, so upon success the gadget applies $R_z(\alpha_0)$ exactly. In the failure case, one would need to apply $R_z(\alpha_0-\alpha_1)$. Thus, modulo the synthesis error in implementing $R_z(\alpha_0-\alpha_1)$, this gadget implements $R_z(\alpha_0)$ exactly. We synthesize $R_z(\alpha_0-\alpha_1)$ with KN~\cite{Kliuchnikov2022} at a high precision $\epsilon_{\mathrm{fb}}$.

\begin{figure}
\includegraphics[width=\columnwidth]{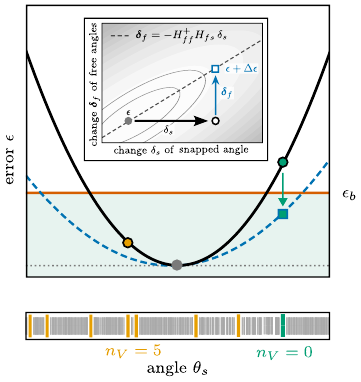}
\caption{A quadratic model of the error $\epsilon$ of a Clifford+$R_z$ circuit  as a function of the snapped angle $\theta_s$. The blue dashed curve represents the predicted error after allowing the free angles $\vtheta_f$ to compensate for a change $\delta_s$. The library of Sec.~\ref{sec:snap_library} is shown at the bottom, and the preferred SNAP choice is the cheap $n_V=0$ SNAP, which is predicted to be recoverable below our error budget $\epsilon_b$. The inset shows the error in the $(\delta_s,\boldsymbol{\delta}_f)$ plane, with directions that are relatively flat. In this way, a big change $\delta_s$ can be well compensated by choosing the appropriate $\boldsymbol{\delta}_f$.}
\label{fig:env_hessian}
\end{figure}

The expected $T$-count of our gadget is
\begin{equation}
\bar{n}_T = n_V + (1 - p)\, n_{\mathrm{KN}}(\epsilon_{\mathrm{fb}}),
\label{eq:gadget_cost}
\end{equation}
where $\bar{n}_T$ is the expected $T$-count, $n_V$ is the $T$-count of $V$, and $n_{\mathrm{KN}}(\epsilon_{\mathrm{fb}})$ is the expected $T$-count of this synthesis. To minimize the $T$-count, it is natural to minimize $n_V$ and the failure probability. An interesting fact is that the set of $R_z$ rotations that can be implemented exactly with high probability is fairly dense, even at small values of $n_V$. Figure~\ref{fig:gadget}(b) shows the angles $\alpha_0$ that our gadget implements exactly with success probability $p \geq 0.9$, grouped by $n_V$. Already at $n_V \leq 8$ there are $201$ such angles, and at $n_V \leq 12$ there are $2129$, about $3 \times 10^{-3}$ apart on average.

Our library contains $27\,496$ angles of this kind, all from gadgets with $k \leq 9$ in Eq.~\eqref{eq:gadget_V} and $n_V \leq 17$. All SNAP results in Secs.~\ref{sec:stateprep} and~\ref{sec:time_evolution} use this library.

\subsection{Angle optimization}
\label{sec:snap_hessian}

The main question at this point is how one can optimize the angles using the discrete set of gadgets in Sec.~\ref{sec:snap_library}. Naively, one can envision a simplistic local strategy. That is, starting with a circuit consisting of $R_z$ rotations and Cliffords, one may try to greedily modify these angles to the ones closest to the set of low-$T$-count angles described in Section~\ref{sec:snap_library}. However, we found that there is a much more effective strategy that outperforms this local strategy.

The central insight is that often the objective functions near the local minimum can be approximated by a quadratic model in the parameters. As a concrete example, suppose we are given an initial state stored in a tensor network. It is often the case that one can learn a circuit consisting of Clifford+$R_z$ or $SU(2)$ gates that can approximate that state~\cite{Ran2020encoding, Haghshenas2022variational, Rudolph2024decomposition}. At the heart of this observation lies the fact that the overlap between the target state and the state prepared by the circuit can be evaluated efficiently classically. In this context, the infidelity will be in principle a complicated function of e.g. the $R_z$ angles. However, near the local minima, this function should be well-approximated by a quadratic function of these angles.

More generally, let $\epsilon(\vtheta)$ be a measure of error that depends on the angles $\vtheta$, and suppose that $\vtheta$ is at a local minimum of $\epsilon$. Replacing one of the angles, say $\theta_s$, with an angle $\alpha$ from the library of Section~\ref{sec:snap_library} will generally increase the error. The question is whether this increase can be compensated by adjusting the remaining angles. We call such a replacement a SNAP, and say that it is recoverable below an error budget $\epsilon_b$ if the remaining angles can be re-optimized so that $\epsilon < \epsilon_b$.

Near the local minimum, the error is well-approximated by
\begin{equation}
\epsilon(\vtheta + \boldsymbol{\delta}) \approx \epsilon(\vtheta) + \frac{1}{2}\boldsymbol{\delta}^{T} H \boldsymbol{\delta}, \qquad H_{ij} = \frac{\partial^{2}\epsilon}{\partial\theta_i\,\partial\theta_j},
\label{eq:hessian}
\end{equation}
where $\boldsymbol{\delta}$ is the change in the angles. Here $i$ and $j$ run over the set of free angles, i.e., the angles that have not yet been replaced by library angles.

A SNAP $\theta_s \to \alpha$ fixes the change in that angle to $\delta_s = \alpha - \theta_s$
(taking $\delta_s$ modulo $2\pi$ in $(-\pi, \pi]$) while allowing arbitrary changes $\boldsymbol{\delta}_f$ to the remaining free angles. Minimizing Eq.~\eqref{eq:hessian} over $\boldsymbol{\delta}_f$ gives
\begin{equation}
\boldsymbol{\delta}_f = -H_{ff}^{+} H_{fs}\,\delta_s,
\label{eq:hess_response}
\end{equation}
where we have partitioned the Hessian into blocks corresponding to free and snapped angles,
\begin{equation}
H=\begin{pmatrix}
    H_{ff} &H_{fs}\\
    H_{sf} &H_{ss}\\
\end{pmatrix}
\end{equation}
and $H_{ff}^{+}$ is the pseudoinverse of the free angle block $H_{ff}$ (because $H_{ff}$ can be singular). The resulting increase in the error is
\begin{equation}
\Delta\epsilon = \frac{\delta_s^{2}}{2}\left(H_{ss} - H_{sf} H_{ff}^{+} H_{fs}\right).
\label{eq:hess_residual}
\end{equation}

The two terms in Eq.~\eqref{eq:hess_residual} have a simple interpretation. The first term, $H_{ss}\delta_s^{2}/2$, is the increase in the error if none of the other angles is adjusted. The second term is the part of this increase that the remaining angles can absorb. Thus, a SNAP that appears costly in isolation can become nearly free once the other angles are allowed to respond; Fig.~\ref{fig:env_hessian} illustrates such a possibility. This is precisely what the local strategy described above misses.

Importantly, once $H$ is computed, Eq.~\eqref{eq:hess_residual} can be evaluated for every pair $(\theta_i,\alpha)$ of a free angle $\theta_i$ and a library angle $\alpha$ without recomputing $H$. This allows us to quickly identify the SNAPs that are likely to be recoverable. Since Eq.~\eqref{eq:hess_residual} is only a second-order estimate, we accept a predicted SNAP only after re-optimizing the remaining angles and checking the error directly, as described in Section~\ref{sec:snap_protocol_consolidated}.

We note that the SNAP protocol could also accept multiple SNAPs at the same time. If $s$ now labels the set of angles snapped together and the vector $\boldsymbol{\delta}_s$ collects their changes, Eq.~\eqref{eq:hess_response} still gives the response of the free angles, and the rest of the analysis follows as well. For simplicity, in this work we consider accepting just a single snap at a time. In principle, however,
the choice to accept multiple SNAPs at once would reduce the number of Hessian computations and re-optimizations required.

\subsection{SNAP protocol}
\label{sec:snap_protocol_consolidated}

\begin{figure}
\centering
\includegraphics[width=\columnwidth]{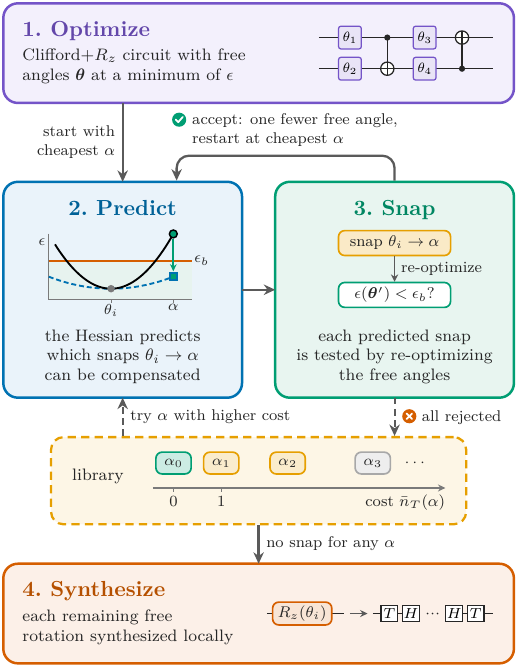}
\caption{Overview of the SNAP protocol. Starting from an optimized Clifford+$R_z$ circuit, SNAP considers library angles $\alpha$ in order of increasing expected cost $\bar n_T(\alpha)$. The Hessian predicts which replacements $\theta_i\to\alpha$ can be compensated by adjusting the remaining free angles. Predicted candidates are tested by snapping and reoptimizing: a replacement is accepted if the resulting error satisfies $\epsilon(\boldsymbol{\theta}')<\epsilon_b$, and the search repeats with one fewer free angle. If no candidate succeeds, higher-cost library angles are considered. When no further snap is found within the budget, the remaining free rotations are synthesized with the standard local approach.}
\label{fig:newfigdavid}
\end{figure}

Generally speaking, the SNAP protocol takes as input a Clifford+$R_z$ circuit, and assumes the following: i) the ability to optimize the angles $\vtheta$ so as to minimize the error $\epsilon$ of the circuit, ii) a library of cheap angles, and iii) the ability to construct the Hessian $H$ of Eq.~\eqref{eq:hessian}. The previous subsections explained how such a library can be created and how the Hessian can be used to quickly estimate whether a SNAP $\theta_s \to \alpha$ is recoverable.

We now describe the complete SNAP protocol, illustrated in Fig.~\ref{fig:newfigdavid}. As discussed in Section~\ref{sec:snap_hessian}, re-optimizing $\vtheta$ for every pair of a free angle $\theta_i$ and a library angle $\alpha$ would be prohibitively expensive, whereas a single Hessian, recomputed after each accepted SNAP, estimates the effect of all such SNAPs at once. Since this estimate is only quadratic, every predicted SNAP is checked by re-optimizing the circuit, and it is accepted only if $\epsilon<\epsilon_b$, where $\epsilon$ denotes the error after re-optimization.

The first step of the SNAP protocol runs once and optimizes all angles $\vtheta$ of the Clifford+$R_z$ circuit. The library contains a list of cheap angles $\alpha$, each with an expected $T$-count $\bar{n}_T(\alpha)$ given by Eq.~\eqref{eq:gadget_cost}. The idea is to prioritize SNAPs with low $\bar{n}_T(\alpha)$. The Hessian is then used to estimate whether a SNAP $\theta_i\to\alpha$ is recoverable for any of the free angles $\theta_i$ in the circuit, starting with $\bar{n}_T(\alpha)=0$, i.e., a Clifford angle. If no such SNAP exists, we allow the cost to be raised, e.g., to $\bar{n}_T(\alpha)=1$. However, if $\theta_s\to\alpha$ is predicted to be recoverable, we test if this is true, since it is possible for the quadratic model to make an inaccurate prediction.  This is done by initializing the circuit angles with $\vtheta'=\vtheta+\boldsymbol{\delta}$, where $\boldsymbol{\delta}_f$ is given by Eq.~\eqref{eq:hess_response}, and then re-optimizing the free angles $\vtheta_f$ so as to minimize $\epsilon$ while keeping the snapped angle fixed. If none of the predicted SNAPs achieves $\epsilon<\epsilon_b$ after re-optimization, we allow the cost $\bar{n}_T(\alpha)$ to increase. However, if a predicted SNAP succeeds, the SNAP is accepted, and the whole process repeats, but with one fewer free angle. The SNAP protocol terminates when all candidate library angles $\alpha$ have been considered for every remaining free angle $\theta_i$, and no further SNAP can be successfully accepted after re-optimization. At that point, every remaining free angle is synthesized using KN.

Two rules limit how many Hessians the predictions need and how many SNAPs we test. With the Hessian recomputed only after an accepted SNAP, which fixes one angle, the predictions need at most $n_\theta + 1$ Hessians, where $n_\theta$ is the number of angles in the circuit. For each Hessian, free angle and cost $\bar{n}_T(\alpha)$, we test at most one of the predicted SNAPs: the SNAP to the library angle of that cost with the lowest predicted error.

\section{State preparation}
\label{sec:stateprep}

We first apply the SNAP protocol to the state preparation problem for the open $N$-spin XXZ chain in a transverse field
\begin{equation}
\begin{split}
\mathcal{H} = {} & J\sum_{n=1}^{N-1} \big( S^x_n S^x_{n+1} + S^y_n S^y_{n+1} + \Delta\, S^z_n S^z_{n+1} \big) + h_x \sum_{n=1}^N S^x_n,
\end{split}
\label{eq:finite_ham}
\end{equation}
where $S^i_n=\sigma^i_n/2$ is the spin-operator at site $n$. This model has been shown to be a good model for the material Cs$_2$CoCl$_4$ with $J=0.23$ meV \cite{laurell2021quantifying}. Further, it was shown to have quantum phase transitions at $h_x/J=0,1.6$; hence we choose to focus our results on these model parameters.

The remainder of this section is organized as follows. In Sec. \ref{sec:stateprepansatz} we describe how we obtain high-fidelity Clifford+$R_z$ circuits that prepare the XXZ ground state. In Sec. \ref{sec:stateprepsnappieces} we describe how to efficiently implement the required pieces for the SNAP protocol: global error minimization and the Hessian construction. We use the library of cheap angles described in Sec. \ref{sec:snap_library}. Finally, in Sec. \ref{sec:stateprepsnapresults} we present the results of the SNAP protocol, demonstrating the improvement SNAP offers.

\subsection{Clifford+$R_z$ circuit construction}
\label{sec:stateprepansatz}

The approach we take to construct a Clifford+$R_z$ circuit that prepares a particular state follows closely the techniques in \cite{sims2026multivariate,raveh2026scalable}. We begin by implementing the density-matrix renormalization group algorithm for the models we consider, obtaining matrix product state (MPS) representations of the ground state \cite{White1992,Schollwock2011}. We then convert this MPS to a tree tensor network (TTN) with bond dimension $\chi$, optimizing over the structure of the tree by searching for the optimal pair of sites to fuse, in the form of a real-space renormalization. These trees represent a collection of isometries, which can each be compiled to generic 2-qubit gates. This is done by considering the isometry as a multi-state compilation problem on a small number of qubits, and searching for the optimal pair of qubits to add a 2-qubit gate.
Instead of compiling into general $SU(4)$ gates, we compile the isometries into $O(4)$ gates, taking advantage of the fact that the ground state of this model is real. This is advantageous since $SU(4)$ will decompose into $15$ $R_z$ gates, while $O(4)$ decomposes into just $6$ $R_z$ gates \cite{wei2012decomposition}.

Rather than compiling the isometries of a single bond dimension to a single target precision, we construct TTNs of varying bond dimensions, and compile them all to several different precisions, giving us a family of $O(4)$ circuits with varying accuracies and gate-count costs. Each of these $O(4)$ gates is then exactly decomposed into Clifford+$R_z$ gates, obtaining a family of Clifford+$R_z$ circuits.

\subsection{Global optimization and Hessian construction}
\label{sec:stateprepsnappieces}

The above approach compiles each isometry to a target precision; however, as described in Sec. \ref{sec:snap}, the SNAP protocol requires the ability to globally optimize the error $\epsilon$, as well as the ability to compute the Hessian. To do this, we construct a TTN that has a high-precision overlap with the MPS, while having the same tree structure as the $\chi$ bond dimension circuit tree. In this way, one can efficiently compute the global overlap
\begin{equation}
F=\langle\phi_{\text{target}}|\psi_{\text{circuit}}\rangle
\end{equation}
by contracting these two trees, since they have the same tree structure.

Continuous optimization of the global objective $F$ is achieved by sweeping through the $R_z$ gates in the circuit, analytically optimizing each angle $\theta_i$ using the environment of its corresponding gate. The cost of a sweep is linear in the number of $R_z$ gates. However, when the global TTN optimization is initialized close to a minimum---as is the case after compiling the isometries individually to Clifford+$R_z$---then few global sweeps are needed to bring the global objective to a minimum.

The last piece required for the SNAP protocol is the ability to construct the Hessian. We evaluate the Hessian of the global (unsquared) overlap infidelity $1-|F|$ exactly.
Derivatives of angles in tensor networks can be computed exactly by inserting differentiated gate tensors into the overlap network and contracting the resulting networks \cite{liao2019differentiable}. For example, to evaluate $dF/d\theta_i$, where $\theta_i$ is the angle of the $i$th free $R_z$ angle, it suffices to replace $R_z(\theta_i)\to-\frac{i}{2}\sigma^zR_z(\theta_i)$, and contract the overlap network. Second derivatives can be evaluated in a similar fashion. The cost of these evaluations scales quadratically with the number of $R_z$ gates.

\subsection{Results}
\label{sec:stateprepsnapresults}

\begin{figure}[t]
\centering
\includegraphics[width=\columnwidth]{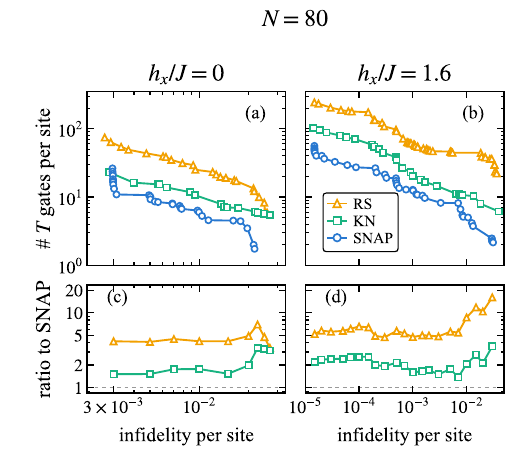}
\caption{Ground-state preparation for the $N=80$ open XXZ chain
with $\Delta=0.25$, at $h_x/J=0$ (a, c) and $1.6$ (b, d).
(a, b) Expected $T$-count per site, $\bar n_T^{\mathrm q}$,
versus squared infidelity per site, $\epsilon=1-|F|^{2/N}$,
for circuits synthesized with RS, KN, and SNAP.
All three methods compile the same family of globally optimized
Clifford+$R_z$ circuits. (c, d) The improvement in the number of $T$ gates that SNAP offers.}
\label{fig:stateprepresults}
\end{figure}

With a family of Clifford+$R_z$ circuits at hand, we first globally optimize each circuit, after which we are ready to synthesize the $R_z$ gates with three approaches: the RS deterministic approach, the KN fallback approach, and finally with the SNAP protocol. Each Clifford+$R_z$ circuit is synthesized with many error budgets. For RS and KN, we choose several synthesis precisions $\epsilon_{\text{synth}}$, and for SNAP we choose multiple global error budgets $\epsilon_b$. Leftover $R_z$ gates that can't be snapped to any of the angles $\alpha$ in the library are then synthesized with the KN protocol to multiple precisions. Choosing multiple synthesis budgets for each Clifford+$R_z$ circuit gives us a large family of Clifford+$T$ circuits for each synthesis protocol, and we select the Pareto front for each protocol to make the comparison. We define the (squared) infidelity per site $\epsilon$ by
\begin{equation}
    \epsilon=1-|F|^{2/N},
    \label{stateprep_epsilon}
\end{equation}
where $N$ denotes the number of qubits, and define $\bar n_T^q$ as the expected number of $T$ gates per qubit (given by dividing the total by $N$).

Figure~\ref{fig:stateprepresults} shows that SNAP lowers the
state-preparation cost throughout the compared accuracy range
for both fields at $N=80$. The improvement of SNAP compared to RS and KN is computed by fixing $\epsilon$, and selecting the cheapest RS/KN/SNAP circuit with infidelity per site at most $\epsilon$, and giving the corresponding $T$-count ratio. Across the plotted errors,
pooling both fields, the median reduction in expected $T$-count
is a factor of $2.05$ relative to KN and $5.76$ relative to RS. Results for $N=10,20,40$ are provided in Appendix \ref{sec:appendix}.

Figure~\ref{fig:circuit} illustrates how these savings arise
in an $N=10$, $h_x/J=1.6$ circuit. At an infidelity-per-site
budget of $10^{-3}$, SNAP reduces the total expected $T$-count
from $1331$ (RS) and $536.4$ (KN) to $98.8$, corresponding
to reductions by factors of $13.5$ and $5.43$, respectively.
In the resulting SNAP circuit, $85\%$ of the rotations
are snapped to Clifford gates, concentrating the remaining non-Clifford
cost in a small subset of rotations.

\begin{figure}[t]
\centering
\includegraphics[width=\columnwidth]{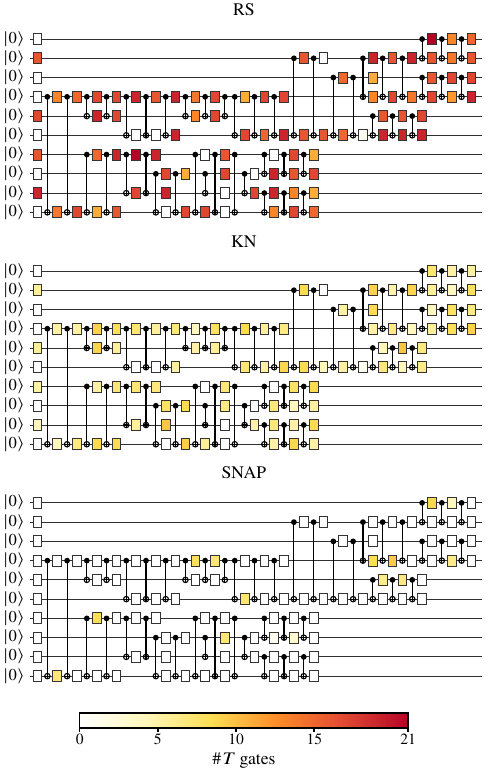}
\caption{Ground state preparation Clifford+$T$ quantum circuits for $N=10$, $h_x/J=1.6$. The circuits were synthesized using three approaches: RS, KN, and SNAP, each the cheapest circuit achieved within the global error budget $\epsilon_b=10^{-3}$. The color bar indicates the number of $T$ gates in single-qubit blocks. The total expected $T$-count decreases from $1331$ (RS) to
$536.4$ (KN) to $98.8$ (SNAP). In the SNAP circuit,
$85\%$ of the rotations are snapped to Clifford gates,
concentrating the remaining non-Clifford cost in only a few locations.}
\label{fig:circuit}
\end{figure}

\section{Time evolution}
\label{sec:time_evolution}

We now apply SNAP to time evolution under the XXZ Hamiltonian $\mathcal{H}$ of Eq.~\eqref{eq:finite_ham} at $\Delta = 0.25$, with $h_x/J=0,1.6$. The target is the time-evolution operator
\begin{equation}
U=e^{-i\mathcal{H}t}.
\label{eq:te_U}
\end{equation}
Typically, evolution circuits $C(\vtheta)$ are obtained directly from Trotter product formulas. Such circuits can be improved by minimizing their infidelity with $U$, which tensor networks can estimate well for short times~\cite{Lin2021compressed,McKeever2023classically,Gibbs2025deep}. In terms of the normalized overlap
\begin{equation}
F=\frac{1}{2^N}\operatorname{Tr}\!\left[U^\dagger C(\vtheta)\right],
\label{eq:evolutionF}
\end{equation}
the circuit's infidelity per site is $1-|F|^{2/N}$, as in Eq.~\eqref{stateprep_epsilon}. We work in the thermodynamic limit $N\to\infty$, where we replace this infidelity by the state infidelity per site averaged over random input states.

On the infinite chain we use translation-invariant (TI) circuits, whose number of distinct rotation angles stays finite as $N\to\infty$. In state preparation, the circuit only has to map the single input $|0\cdots0\rangle$ to the target state, so it need not be TI. In dynamics, the circuit must reproduce $U$ on every TI input state, and since $U$ is TI on the infinite chain, a TI circuit is the natural choice.

In Sec.~\ref{sec:time_evolution_setup} we define the circuits, their error on the infinite chain, and the inputs we train and test them on; in Sec.~\ref{sec:time_evolution_training} we describe how we optimize them and compute their Hessian; and in Sec.~\ref{sec:time_evolution_results} we report the improvements SNAP offers over RS and KN.

\subsection{Circuit and error}
\label{sec:time_evolution_setup}

An infinite TI circuit $C(\vtheta)$ is a brickwork circuit of depth $D$. The $\ell$th layer applies the same two-qubit gate $G(\vtheta_\ell)$ to every pair of neighboring sites $(n, n+1)$ with $n$ even when $\ell$ is even, and with $n$ odd when $\ell$ is odd, so the circuit has a two-site unit cell. Here $\vtheta_\ell$ collects the angles of layer $\ell$, and $\vtheta$ collects the angles of all layers. The structure of $G(\vtheta_\ell)$ closely follows the form of a first-order Trotter circuit:
\begin{equation}
G(\vtheta_\ell) = e^{-i\theta^{xx}_\ell XX/2}\, e^{-i\theta^{yy}_\ell YY/2}\, e^{-i\theta^{zz}_\ell ZZ/2}\, Q_\ell,
\label{eq:te_gate}
\end{equation}
where $Q_\ell$ is the field term,
\begin{equation}
Q_\ell =
\begin{cases}
I,
& h_x/J=0,\\[4pt]
R_x(\theta^{x}_{\ell,1})\otimes R_x(\theta^{x}_{\ell,2}),
& h_x/J=1.6.
\end{cases}
\end{equation}
Here $R_x(\theta) = e^{-i\theta X/2}$, and the indices $1$ and $2$ label sites $n$ and $n+1$. Each rotation of $G(\vtheta_\ell)$ is an $R_z$ rotation conjugated by Cliffords, so the gate has three $R_z$ rotations at $h_x/J = 0$ and five at $h_x/J = 1.6$.

Given such a circuit $C(\vtheta)$, one can simulate its action on an infinite input state via the infinite time-evolving block decimation (iTEBD) algorithm~\cite{Vidal2007}. This algorithm considers an infinite MPS (iMPS) with a two-site unit cell, and gives an approach for simulating the action of a TI layer of two-qubit gates on such an iMPS, obtaining a new iMPS with a two-site unit cell with larger bond dimension (that can then be truncated). Infinite evolution circuits can be simulated in this way for short times $t$: the entanglement of the evolved state typically grows linearly with time, so the bond dimension it requires grows exponentially and remains small only at short times~\cite{Schollwock2011}.

The overlap of two iMPSs $|\psi\rangle\neq|\phi\rangle$ necessarily vanishes in the thermodynamic limit. However, the overlap per site doesn't generally vanish, and can be efficiently computed by looking at the leading eigenvalue $\lambda$ of the mixed transfer matrix of the unit cells of $|\psi\rangle$ and $|\phi\rangle$~\cite{Vidal2007}. Indeed, $|\lambda|^2$ represents the (squared) fidelity per unit cell, and hence $1-|\lambda|$ represents the state infidelity per site (analogous to $\epsilon$ defined in Eq.~\eqref{stateprep_epsilon}).

The error of a circuit that approximates the time evolution under a local Hamiltonian can be estimated efficiently from the circuit's action on random MPSs of low bond dimension~\cite{Caro2023,Gibbs2024dynamical,Gibbs2025infinite}. Concretely, with $K$ random iMPSs $|\phi_j\rangle$, we compare each $C(\vtheta)|\phi_j\rangle$ with $U|\phi_j\rangle$ and define the error of $C(\vtheta)$ as
\begin{equation}
\epsilon(\vtheta) = 1 - \frac{1}{K} \sum_{j=1}^{K} |\lambda_j(\vtheta)|,
\label{eq:te_eps}
\end{equation}
where $\lambda_j(\vtheta)$ is the leading eigenvalue of the mixed transfer matrix from the overlap of $\langle\phi_j|U^\dagger C(\vtheta)|\phi_j\rangle$, and is computed via iTEBD of the two states.

Following Ref.~\cite{Gibbs2025infinite}, we train each circuit by minimizing its training error $\epsilon(\vtheta)$ on $K=4$ fixed random iMPSs of bond dimension $\chi=2$. We then test it with Eq.~\eqref{eq:te_eps} on 100 further random iMPSs of the same bond dimension. Despite the small training set, the test error of the circuit trained at each depth is at most $1.5$ times its training error at $h_x/J=0$ and at most $3.4$ times at $h_x/J=1.6$. We also evaluate each trained circuit on 100 random iMPSs of bond dimension $\chi=8$, outside the training distribution. Its error on these states is at most $1.7$ times its test error. Every error we report in Sec.~\ref{sec:time_evolution_results} is this test error. As a mean over 100 inputs, each test error has a standard error below $7\%$ of its value.

To obtain the evolved inputs $U|\phi_j\rangle$ used for training and testing, we replace $U$ by a fourth-order product formula~\cite{Suzuki1991} with time step $0.1/J$, which has at least a hundred layers. We estimate the error of this formula by evolving the four training inputs again with the same formula at the smaller time step $0.025/J$ and computing the state infidelity per site between the two sets of evolved states. This error is at least two orders of magnitude below the training error of every circuit we optimize. This formula is thus an accurate approximation of $U$, while the circuits $C(\vtheta)$ are low-depth, with at most a few tens of layers.

\subsection{Circuit optimization and Hessian construction}
\label{sec:time_evolution_training}

As in Sec.~\ref{sec:stateprep}, we need a family of circuits with varying error and cost, so we train circuits of varying depth $D$. For each depth, we initialize the angles in three ways: i) equal to the angles of first-order Trotter, ii) equal to those angles plus Gaussian noise of standard deviation $0.1$, and iii) with the circuit obtained at the previous, shallower depth, padded with identity layers.

The environment sweeps of Sec.~\ref{sec:stateprep} do not apply here: each angle sets the same gate in every unit cell, so $\lambda_j$ is not linear in any one gate. Instead, we compute the gradient $\boldsymbol{g}=\nabla\epsilon$ exactly, up to the iTEBD truncation. For an angle $\theta_i$ in layer $\ell$, we apply the layers before $\ell$ to $|\phi_j\rangle$ and the inverses of the layers after $\ell$ to $U|\phi_j\rangle$. Then $\lambda_j$ is the leading eigenvalue of a mixed transfer matrix $E_j$ of these two states that contains layer $\ell$ explicitly, and
\begin{equation}
\frac{\partial\lambda_j}{\partial\theta_i} = \frac{\langle l_j|\,\partial_{\theta_i} E_j\,|r_j\rangle}{\langle l_j|r_j\rangle},
\label{eq:te_grad}
\end{equation}
where $\langle l_j|$ and $|r_j\rangle$ are the left and right leading eigenvectors of $E_j$, and $\partial_{\theta_i} E_j$ replaces the rotation $e^{-i\theta_i P/2}$ that carries $\theta_i$, with $P$ one of $XX$, $YY$, $ZZ$ or $X$, by its derivative $e^{-i(\theta_i+\pi)P/2}/2$. The gradient of $|\lambda_j|$ then follows from $\partial|\lambda_j|/\partial\theta_i = \mathrm{Re}(\lambda_j^*\,\partial\lambda_j/\partial\theta_i)/|\lambda_j|$.

From the gradient $\boldsymbol{g}$, we write each column of the Hessian $H$ of $\epsilon(\vtheta)$ as a limit of central differences,
\begin{equation}
H\boldsymbol{e}_i = \lim_{\gamma\to 0} \frac{\boldsymbol{g}(\vtheta + \gamma\boldsymbol{e}_i) - \boldsymbol{g}(\vtheta - \gamma\boldsymbol{e}_i)}{2\gamma},
\label{eq:te_hessian}
\end{equation}
where $\boldsymbol{e}_i$ is the unit vector along the angle $\theta_i$. We evaluate the quotient at a small finite step $\gamma$ and symmetrize the resulting matrix. With every angle of a depth-$D$ circuit free, $H$ is $3D \times 3D$ at $h_x/J = 0$ and $5D \times 5D$ at $h_x/J = 1.6$.

With $\boldsymbol{g}$ and $H$, we minimize the training error from each initialization with a trust-region Newton approach~\cite{NocedalWright2006}, and keep the circuit with the lowest training error.

\subsection{Results}
\label{sec:time_evolution_results}

\begin{figure}[tp]
\centering
\includegraphics{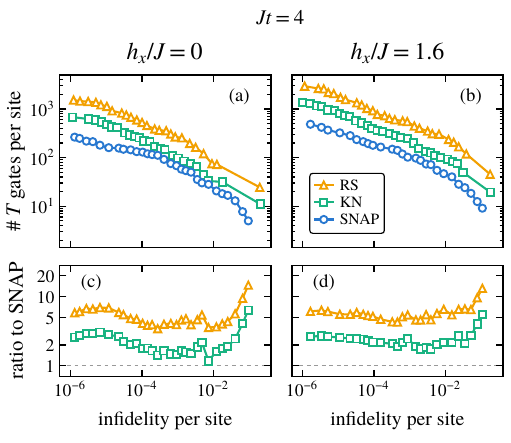}

\caption{Cost of time-evolution circuits synthesized with RS, KN, and SNAP for the infinite XXZ chain with $\Delta = 0.25$ at $Jt = 4$: $h_x/J = 0$ (a,~c) and $h_x/J = 1.6$ (b,~d). (a,~b) Expected $T$-count per site, $\bar n_T^q$, of each method's cheapest circuits versus their infidelity per site $\epsilon$, Eq.~\eqref{eq:te_eps}, on 100 random test iMPSs. (c,~d) For each SNAP circuit in (a,~b), $\bar n_T^q$ of the cheapest RS and the cheapest KN circuit at least as accurate, divided by that of the SNAP circuit and plotted at its $\epsilon$. Each SNAP circuit in (a,~b) needs fewer $T$ gates than every RS and KN circuit at least as accurate.}
\label{fig:te_t4}
\end{figure}

As in Sec.~\ref{sec:stateprep}, we synthesize each optimized Clifford+$R_z$ circuit in the family to many different synthesis budgets. They are synthesized with all three approaches: RS, KN, and SNAP. For each approach, we keep the cheapest circuit at each error $\epsilon$, as measured by the expected $T$-gate count per site $\bar n_T^q$.

Fig.~\ref{fig:te_t4} shows the results of these three synthesis approaches for evolution at time $Jt=4$. In panels (c,~d), we compute the improvement of SNAP as in Sec.~\ref{sec:stateprep}, with $\epsilon$ fixed at the infidelity per site of each of SNAP's cheapest circuits. We see that SNAP offers a median of $5.0\times$ $T$-gate reduction compared to RS, and a $2.1\times$ reduction compared to KN. About a third of all angles are snapped to Clifford angles, contributing no cost. Results for smaller evolution times $Jt=1,2,3$ are given in Appendix \ref{sec:appendix}.

\section{End-to-end analysis}
\label{sec:end-to-end}

We have previously demonstrated the benefits the SNAP protocol has to offer for state preparation and evolution accuracies. We now show how this translates when the accuracy is given by a measured observable. For this purpose, we consider measuring the dynamical structure factor (DSF) of the XXZ model with $\Delta=0.25$ and transverse field $h_x$. This observable is particularly relevant for this model, as this is a good model for the quasi-1D material Cs$_2$CoCl$_4$, and the DSF has been experimentally measured using inelastic neutron scattering \cite{laurell2021quantifying}. Recently, there has been substantial interest in computing DSFs on quantum computers \cite{lee2026benchmarking}, and there has even been an $N=36$ DSF measurement on a noisy quantum computer for this particular model \cite{kokkas2026quantum}. For a fault-tolerant simulation, however, it is expected that devices in the coming years will be limited in the number of $T$ gates that can be applied in a single shot; hence, reducing the number of $T$ gates in a single shot is of particular importance for near-term devices.

In this section, we summarize how the DSF is calculated on a quantum computer, and how we measure the DSF error from an approximate quantum circuit. Then we present the results of our DSF simulations from the circuits obtained in the previous sections.

\subsection{DSF quantum circuits}
\label{sec:dsf_error}

\begin{figure}[t]
\centering
\includegraphics[width=\columnwidth]{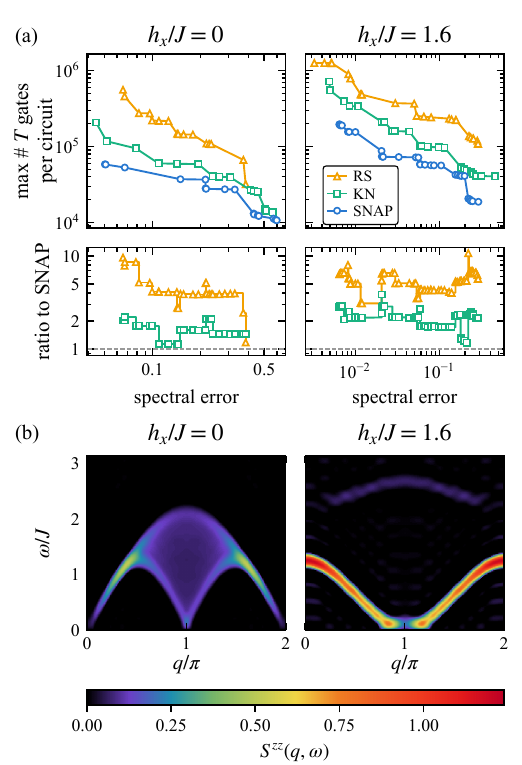}
\caption{Applying the SNAP protocol for an end-to-end DSF experiment. We compute the longitudinal DSF for the open
$N=80$ XXZ chain.
(a) Maximum expected $T$-count per circuit,
$\bar n_T^{\mathrm{max}}$, against spectral error
$\epsilon_{\mathrm{DSF}}$.
(b) Representative SNAP spectra with errors $6.87\%$ and $8.56\%$,
respectively.
For the displayed spectra, the maximum expected $T$-count per circuit
decreases from approximately $457{,}662$ (RS) to $117{,}597$ (KN)
to $54{,}267$ (SNAP) at $h_x/J=0$, and from $242{,}630$ (RS)
to $99{,}414$ (KN) to $56{,}604$ (SNAP) at $h_x/J=1.6$.}
\label{fig:dsf}
\end{figure}

At zero temperature, the longitudinal DSF of a Hamiltonian $\mathcal{H}$ is given by
\begin{equation}
S^{zz}(q,\omega)
=-\frac{1}{\pi}\operatorname{Im}G^{zz}_{R}(q,\omega),
\qquad \omega>0,
\end{equation}
where $G^{zz}_{R}$ is the retarded Green's function
\begin{equation}
G^{zz}_{R}(q,\omega)
=-i\int_0^\infty dt\,e^{i\omega t}
\sum_r e^{-iqr}
\langle[S^z_r(t),S^z_0(0)]\rangle,
\label{eq:RGF}
\end{equation}
with the expectation taken in the ground state $|\psi\rangle$ of $\mathcal{H}$. This can be estimated on a quantum computer by preparing the ground state $|\psi\rangle$, applying one or more perturbations $V_0$ at the center of the chain, and evolving with $U=e^{-i\mathcal{H}t}$ \cite{lee2026benchmarking}. The spin correlation in Eq. \ref{eq:RGF} can be computed by measuring $\langle V_0^\dagger U^\dagger S_rUV_0\rangle$. Hence, the DSF is computed by measuring the spin correlations at time $t=m\Delta t$, for $m=1,\ldots,N_t$, and taking a Fourier transform over space and time domains.

Given quantum circuits for state preparation and evolution, we want to compute the error associated with having approximate circuits for these components. To do this, we compute the DSF for the DMRG-obtained ground state, and with a high-accuracy fourth-order Trotter circuit. To compare the DSF error from approximate circuits, we compute the normalized $L^2$ spectral error
\begin{equation}
    \epsilon_{\mathrm{DSF}}=
    \left[
    \frac{\sum_{q,\omega}
    \big|S_{\text{circuit}}^{zz}(q,\omega)-S^{zz}_{\mathrm{ref}}(q,\omega)\big|^2}
    {\sum_{q,\omega}\big|S^{zz}_{\mathrm{ref}}(q,\omega)\big|^2}
    \right]^{1/2}.
\label{eq:dsf_error}
\end{equation}
Note that alternative approaches to defining the error $\epsilon_{\mathrm{DSF}}$ are considered in \cite{buchs2026validation}.

\subsection{Results}
\label{sec:dsf_costs}

We compute the DSF of the $N=80$ XXZ model with many state preparation and evolution circuits obtained in Sections \ref{sec:stateprep} and \ref{sec:time_evolution}, for the various synthesis choices. We measure the spin correlations at $Jt=1,\ldots,20$, composing the compiled $Jt=4$ block with the
$Jt=1,2,3$ blocks as needed.
The translationally invariant circuits are restricted to the open chain,
retaining the single-qubit field rotations at its ends.
As discussed in \cite{buchs2026validation,kokkas2026quantum}, we use a discrete prolate spheroidal sequence taper when implementing our Fourier transforms, and average the spectra at $q$ and $2\pi-q$.

Since quantum computers are expected to have a limited $T$-gate budget per shot, we report the maximum expected $T$-count among the circuits required to compute the DSF. This corresponds to the expected $T$-count of the $Jt=20$ evolution circuit, plus the state-preparation cost. In practice, many such shots will be required to estimate the spin correlations at the various time steps.

Figure~\ref{fig:dsf} compares the cost--error frontiers obtained with
SNAP, KN, and RS.
The representative spectra in panel~(b) have errors below $10\%$ and
require fewer than $5.7\times10^4$ expected $T$ gates per circuit.
For these spectra, SNAP reduces the cost by factors of approximately
$1.8$--$2.2$ relative to KN and $4.3$--$8.4$ relative to RS, using the cheapest baseline at least as accurate in each case. The reductions obtained for the individual subroutines therefore persist when accuracy is assessed through the target spectrum.

\section{Discussion}
\label{sec:discussion}

In this work, we introduced SNAP, a synthesis protocol that reduces the cost of quantum circuits by optimizing over a global error objective rather than independently synthesizing each rotation. The central advantage of this approach is that quantum circuits often possess considerable freedom in their parameters: different choices of rotation angles can produce nearly identical states or unitaries, while having substantially different synthesis costs. SNAP exploits this freedom by replacing rotations with cheaper ones and allowing the remaining parameters to compensate. This flexibility may be particularly valuable in overparameterized circuits, where the additional degrees of freedom provide more opportunities to reduce synthesis costs without sacrificing accuracy.

While we focused on fidelity-based objectives for state preparation and time evolution, SNAP can be applied to other objectives, such as energy minimization for ground-state preparation. We expect SNAP can similarly give substantial improvements to taper-state preparation and controlled time evolution, which are fundamental pieces required for tapered quantum phase estimation \cite{raveh2026scalable}.

Similarly, SNAP is not tied to a particular library of cheap angles. While we used the non-mixed fallback protocol in this work, one could construct libraries using deterministic Clifford+$T$ synthesis, mixed fallback strategies, catalytic rotations, or other implementations of continuous gates such as the STAR architecture \cite{ismail2026transversal}. The essential requirements are a library of available rotations and an associated cost model. In forthcoming work~\cite{forthcoming}, we extend SNAP to alternative synthesis strategies, including mixed fallback~\cite{Kliuchnikov2022} and catalytic rotations~\cite{amy2023catalytic,kim2026catalytic}, and demonstrate that the protocol continues to offer improvements over synthesis without SNAP.

Finally, a promising direction is to integrate SNAP directly into circuit construction. Currently, SNAP reduces synthesis costs within a fixed circuit architecture, limiting the freedom available to compensate for snapped rotations. A synthesis-aware compilation procedure could instead jointly optimize the circuit structure and rotation angles, searching for architectures that achieve the desired accuracy at lower fault-tolerant cost.

\section*{Acknowledgment}
We would like to thank I.K.’s soon-to-be-born child for motivating us to finish this project in a timely fashion. S.G., D.R., and I.K. were supported by the U.S. Department of Energy, Office of Science, Advanced Scientific Computing Research, under the Genesis Mission, Award No. DE-SC0026693, and by the Quantum Science Center (QSC), a National Quantum Information Science Research Center of the U.S. Department of Energy (DOE).
L.C. was supported by the Laboratory Directed Research and Development (LDRD) program of Los Alamos National Laboratory (LANL) under project number 20260043DR. Artificial intelligence assisted with code development for the numerical analysis presented in this work.

\bibliography{references}

\appendix

\section{Supplemental state preparation and evolution data}
\label{sec:appendix}

\begin{figure*}[p]
\centering

\begin{minipage}[t]{0.49\textwidth}
\centering
\includegraphics[width=\linewidth]{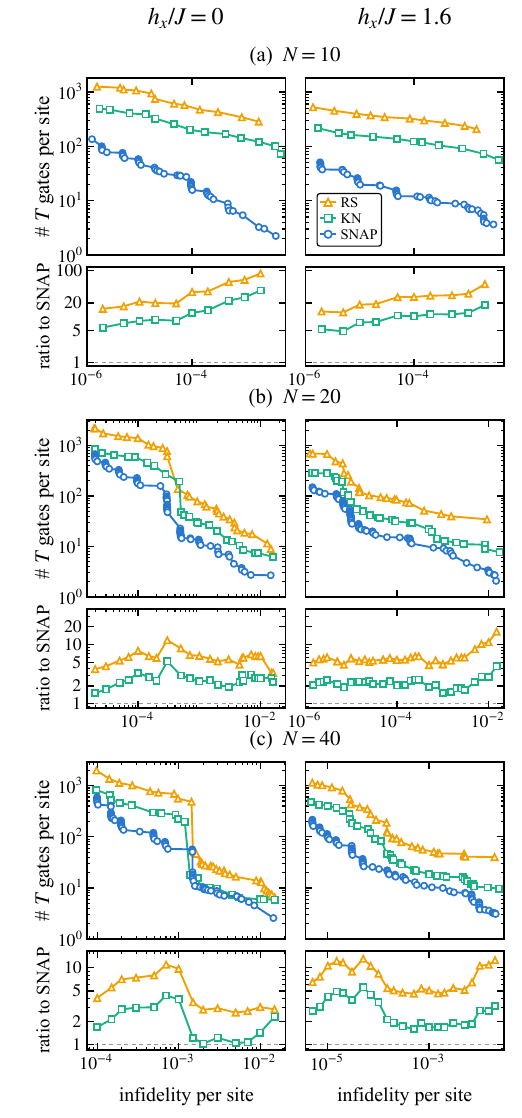}
\caption{Ground-state preparation circuits synthesized with RS, KN, and SNAP for the open XXZ chain with $\Delta = 0.25$ at $h_x/J = 0$ (left) and $h_x/J = 1.6$ (right), for $N = 10$ (a), $20$ (b), and $40$ (c). Upper panels of each block: the expected number of $T$ gates per site of each method's cheapest circuits against their infidelity per site $\epsilon$. Lower panels: the improvement SNAP offers over RS and KN.}
\label{fig:sp_tcount}
\end{minipage}
\hfill
\begin{minipage}[t]{0.49\textwidth}
\centering
\includegraphics[width=\linewidth]{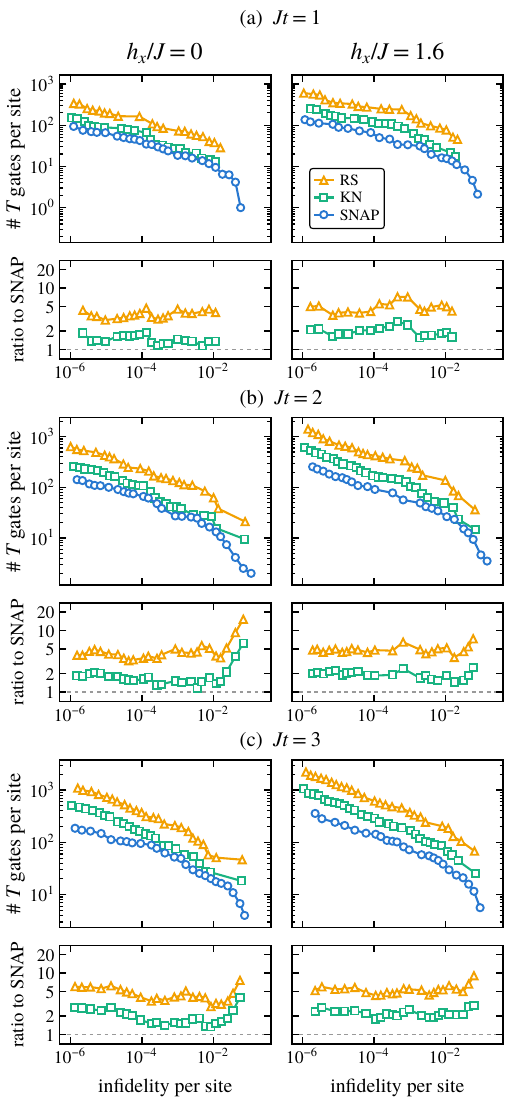}
\caption{Cost of time-evolution circuits synthesized with RS, KN, and SNAP for the infinite XXZ chain with $\Delta = 0.25$ at $h_x/J = 0$ (left) and $h_x/J = 1.6$ (right), at $Jt = 1$ (a), $2$ (b), and $3$ (c). Upper panels of each block: the expected number of $T$ gates per site of each method's cheapest circuits against their infidelity per site $\epsilon$. Lower panels: the improvement SNAP offers over RS and KN.}
\label{fig:te_tcount}
\end{minipage}

\end{figure*}

This Appendix contains supplementary state-preparation and time-evolution results for smaller system sizes and shorter evolution times than those presented in Sections~\ref{sec:stateprep} and \ref{sec:time_evolution}. Figure~\ref{fig:sp_tcount} shows that SNAP outperforms RS and KN for all system sizes considered, although the improvement decreases with increasing $N$. We hypothesize that this trend arises because SNAP is applied only after the Clifford+$R_z$ circuit has been constructed, restricting the optimization to a fixed circuit architecture. Integrating SNAP directly into circuit construction could expand the search space, allowing the compiler to identify architectures that admit cheaper synthesis from the outset. Fig. \ref{fig:te_tcount} shows that for time evolution, when working in the thermodynamic limit, the improvement is quite stable across different choices of times $t$.

\end{document}